\documentclass[aps,pra,twocolumn,nofootinbib,floatfix]{revtex4-2}

\usepackage{graphicx}
\usepackage{amsmath,amssymb}
\usepackage{xcolor}
\usepackage{siunitx}
\usepackage[colorlinks=true,allcolors={blue!55!black}]{hyperref}

\newcommand{\RecF}{0.70(4)}        \newcommand{\RecKept}{36\%}
\newcommand{\RecFbig}{0.56(3)}     \newcommand{\RecKeptbig}{28\%}
\newcommand{\PostF}{0.60}          \newcommand{\PostKept}{46\%}
\newcommand{\FezKeptPct}{4}       \newcommand{\BaoN}{60}             \newcommand{\BaoF}{0.595(8)}
\newcommand{\KumarN}{45}           \newcommand{\IonN}{94}             \newcommand{\IonF}{0.64(2)}

\newcommand{\CtlDraw}{0.01}            

\newcommand{\SearchGamma}{0.0031}
\newcommand{\SearchScaleP}{0.9916}
\newcommand{\SearchScaleC}{1.1341}

\newcommand{\Ndev}{120}
\newcommand{\Tone}{180}
\newcommand{\Ttwo}{149}
\newcommand{\CZerr}{0.18\%}
\newcommand{\SXerr}{0.024\%}
\newcommand{\Readerr}{0.46\%}
\newcommand{\CZns}{68}
\newcommand{\NreferenceDays}{two}
\newcommand{\DesignDates}{22 and 23 November 2026}
\newcommand{\ChecksRef}{14--15}
\newcommand{\ChecksRefOne}{15}
\newcommand{\NoWaitLift}{0.04}
\newcommand{\WaitFlips}{0.010(3)}
\newcommand{\WaitFlipsF}{0.010}
\newcommand{\ProdSixtyFour}{0.23(21)\%}
\newcommand{\ProdAll}{0.8(8)\%}
\newcommand{\ProdP}{-0.0008(9)}
\newcommand{\ScaleHundred}{0.39}
\newcommand{\ScaleMarginHundred}{0.35\%}
\newcommand{\ScaleMarginHundredWorst}{0.29\%}
\newcommand{\CtlLockOwnShift}{0.001(2)}
\newcommand{\StartInOneLimitHundred}{0.0156(14)}
\newcommand{\InCircuitGapHundred}{0.021(7)}
\newcommand{\FallWorst}{0.618(14)}
\newcommand{\TauCtlLock}{98.9}
\newcommand{\TauCtl}{45.9}
\newcommand{\TauBF}{35.5}
\newcommand{\TauBare}{27.9}
\newcommand{\TauGain}{3.5}
\newcommand{\TauCutTiming}{54\%}
\newcommand{\TauCutTree}{21\%}
\newcommand{\DepthBare}{13}
\newcommand{\FctlLock}{0.318(14)}
\newcommand{\Fctl}{0.458(13)}
\newcommand{\FctlTree}{0.551(10)}
\newcommand{\Fall}{0.643(10)}
\newcommand{\FallRaw}{0.328(8)}
\newcommand{\FCheckedPost}{0.757(8)}
\newcommand{\KeptCheckedPost}{79\%}
\newcommand{\FOneEleven}{0.589(8)}
\newcommand{\FBothOneEleven}{0.555(8)}
\newcommand{\FOneFourteen}{0.579(8)}
\newcommand{\FBothOneFourteen}{0.543(8)}
\newcommand{\ProdAllOneFourteenLower}{3.2(9)\%}
\newcommand{\ScaleMarginOneFourteen}{0.18\%}
\newcommand{\ScaleMarginOneFourteenWorst}{0.10\%}
\newcommand{\ProdAllOneFourteenStateOneLower}{0.1(9)\%}
\newcommand{\ProdAllOneFourteenStateTwoHigher}{2.0(11)\%}
\newcommand{\ProdAllOneFourteenPooled}{-0.7(15)\%}
\newcommand{\HeatingDayOne}{q19}
\newcommand{\WaitIdle}{1.55}
\newcommand{\WaitOwnLater}{0.8}
\newcommand{\ChiProdSixtyFour}{3.57}
\newcommand{\ChiProdAll}{4.46}
\newcommand{\ChiProdP}{4.40}
\newcommand{\ChiDof}{1}
\newcommand{\StepLnF}{0.153(23)}
\newcommand{\StepLnGates}{0.091}
\newcommand{\StepLnTau}{0.052}
\newcommand{\StepLnRest}{0.010}
\newcommand{\StepTauFall}{7.6}
\newcommand{\StepShareGates}{60\%}
\newcommand{\StepShareTau}{a third}
\newcommand{\IdleSlope}{6.9(10)}
\newcommand{\RawDate}{12 December 2026}
\newcommand{\PhaseLeftAll}{$11^\circ$}
\newcommand{\RawArms}{56--88}
\newcommand{\RawN}{76}
\newcommand{\RawF}{0.5358(17)}
\newcommand{\RawFOsc}{0.5364(15)}
\newcommand{\RawSigma}{21}
\newcommand{\RawNextN}{80}
\newcommand{\RawNextF}{0.504(2)}
\newcommand{\RawSlope}{0.007}
\newcommand{\NtableJobs}{six}
\newcommand{\CarryBlockSum}{0.000(4)}
\newcommand{\StartZeroLine}{0.0026(13)}
\newcommand{\StartZeroLineEvery}{0.0042(16)}
\newcommand{\StartExcessMax}{0.7\%}
\newcommand{\HeatingSizes}{q99}
\newcommand{\HeatingDayThree}{q10 in two jobs and q73 in one job}
\newcommand{\WaitLong}{6.34}
\newcommand{\FShiftDirectLow}{-0.0059(17)}
\newcommand{\FShiftDirectHigh}{0.010(3)}

\newcommand{\papertitle}{Superconducting GHZ states beyond 100 qubits without post-selection}
\newcommand{\paperauthor}{Paul Gauthier}
\newcommand{\paperaffil}{Independent Researcher, Santa Barbara, California}
\AtBeginDocument{
    \hypersetup{pdftitle={\papertitle}}
  \hypersetup{pdfauthor={\paperauthor}}}

\providecommand{\ket}[1]{|#1\rangle}
\newcommand{\zeros}{0\cdots0}
\newcommand{\ones}{1\cdots1}
\newcommand{\qus}{qubit$\cdot\mu$s}

\makeatletter
  \newcommand{\thispaper}{this article}
  \newcommand{\introsec}{\section{Introduction}}
  \newcommand{\mainsec}[1]{\section{#1}}
  \newcommand{\unnumsec}[1]{\section*{#1}}
  \newcommand{\emsection}[1]{\section{#1}}
  
  \newcommand{\emref}[1]{Appendix~\ref{#1}}
  
  \newcommand{\thesmref}[1]{Appendix~\ref{#1}}
\makeatother
 
\begin{document}

\title{\papertitle}
\author{\paperauthor}
\affiliation{\paperaffil}

\begin{abstract}
Greenberger--Horne--Zeilinger states of more than \BaoN{} superconducting qubits have been certified only on post-selected shots. We
prepare and certify them on the \Ndev-qubit processor ibm\_phoenix with every shot kept. With readout mitigation, a
100-qubit state has fidelity \Fall, and states of up to 114 qubits exceed the $1/2$ entanglement threshold. Without
readout mitigation, a \RawN-qubit state reaches \RawF, compared to the previous superconducting result of \KumarN{}
qubits. The states are prepared by trees of CNOT gates, which expose each qubit to decoherence from the moment it is
entangled until readout. We therefore choose the trees and the gate timing together so that each qubit joins as late
as possible. Probes of the processor identify the noisiest qubits and couplers, which the trees avoid.
\end{abstract}

\maketitle

\introsec

For an $N$-qubit Greenberger--Horne--Zeilinger (GHZ) state~\cite{greenberger1990bell}, $(\ket{\zeros}+\ket{\ones})/\sqrt2$, a fidelity $F$ above
$1/2$ certifies that all $N$ qubits are genuinely entangled~\cite{guhne2009entanglement}. But what a reported $F$
means also depends on whether post-selection or readout mitigation was used. With post-selection, every shot that fails
a check is discarded, and the reported $F$ is for the state conditioned on passing the checks. In a parity check, for
example, an ancilla qubit measures $ZZ$ on two qubits of the state, and a wrong parity fails the check. Readout mitigation is an
independent step, which can be applied to whichever shots are kept. It uses error rates from a separate calibration to
correct the measured statistics for readout errors, and if the calibration is accurate, the mitigated $F$ is the fidelity
of the state just before readout.

The largest superconducting GHZ states have all relied on
post-selection~\cite{liao2025achieving,javadi2025bigcats,ibm2025post140}. \mbox{Javadi-Abhari}
\emph{et al.}~\cite{javadi2025bigcats} post-select on parity checks, apply readout mitigation, and report $F=\RecF$ at
100 qubits (\RecKept{} of shots kept) and \RecFbig{} at 120
qubits (\RecKeptbig{} kept). IBM later announced a 140-qubit state at $F=\PostF$ with \PostKept{} of the shots
kept~\cite{ibm2025post140}. Without post-selection, certified superconducting GHZ states reach \BaoN{} qubits
with mitigation, at $F=\BaoF$~\cite{bao2024creating}. Without post-selection or mitigation,
Ref.~\cite{kumar2026quantum} reports genuine entanglement up to \KumarN{} qubits, on Google's Willow processor
within a study of measurement contextuality. To our knowledge, the largest prior
GHZ state certified without post-selection on any platform has \IonN{} trapped ions at $F=\IonF$, also without
mitigation~\cite{dasu2026computing}.

In a unitary GHZ preparation, a tree of CNOT gates spreads the superposition from a root qubit. Until a qubit is
entangled into the state by a gate, it remains in $\ket0$. On a superconducting processor, $\ket0$ is the ground
state, where the qubit neither dephases nor decays. But once the qubit is entangled, it is exposed to decoherence
until it is read out, so running its entangling gate later shortens that exposure. We
therefore treat the total idle time of all the qubits in the state, the qubit-time $\tau$, as the cost of a
preparation, and this cost depends on both the tree geometry and the gate timing.
A similar analysis of a one-dimensional chain appears in Ref.~\cite{baumer2024efficient}.

Published two-dimensional superconducting experiments have used breadth-first or minimum-depth
trees~\cite{mooney2021generation,kam2024characterization,liao2025achieving,javadi2025bigcats}, which keep the two-qubit
gate depth low. Low depth, however, is only a heuristic for low $\tau$. This is because the depth only limits how long the first
qubits to join are exposed to decoherence, while $\tau$ adds up the exposure of every qubit.

For a given tree, the gate schedule decides when each qubit joins the state. Under as-late-as-possible (ALAP) scheduling, each gate
runs as late as the gates after it allow, so each qubit stays in its ground state for as long as possible. Putting a
barrier after each layer (lockstep execution) or running the gates as soon as possible entangles qubits earlier than
needed, which increases $\tau$. Yet published reports often leave the gate schedule unstated or execute the gates layer by layer
in lockstep~\cite{bao2024creating}.

More recently, several groups have taken idle time into account, without minimizing it across both tree geometry and
gate timing.
In Ref.~\cite{javadi2025bigcats}, early idle time was reduced by temporarily uncomputing one qubit in the 120-qubit
circuit, and one public script from that work uses ALAP scheduling. However,
the circuits in that work use breadth-first trees, and its other public scripts keep the layer-by-layer timing. The
public code for the \KumarN-qubit result of Ref.~\cite{kumar2026quantum} also schedules breadth-first trees ALAP{},
with dynamical decoupling~\cite{kumar2025code}. A recent IQM
announcement~\cite{iqm2026emerald} and public tree-search routine~\cite{iqm2026sdk} weigh gate fidelity
against summed idle time when choosing the circuit, but that routine uses as-soon-as-possible scheduling.

Here we reduce $\tau$ through both the tree geometry and the gate timing, in circuits built on qubits and couplers chosen
from probes of the chip.
On the \Ndev-qubit processor ibm\_phoenix, with readout mitigation and no post-selection, a 100-qubit state reaches
$F=\Fall$, and states of 111 and 114 qubits reach \FOneEleven{} and \FOneFourteen. Each of these states exceeds the
size of any prior GHZ state certified without post-selection, including the \IonN-ion state, though the ion measurement required no readout mitigation. Without
mitigation, our largest certified state has \RawN{} qubits at $F=\RawF$, compared with \KumarN{} qubits reported previously on
superconducting processors.

\begin{figure*}[t]
\includegraphics{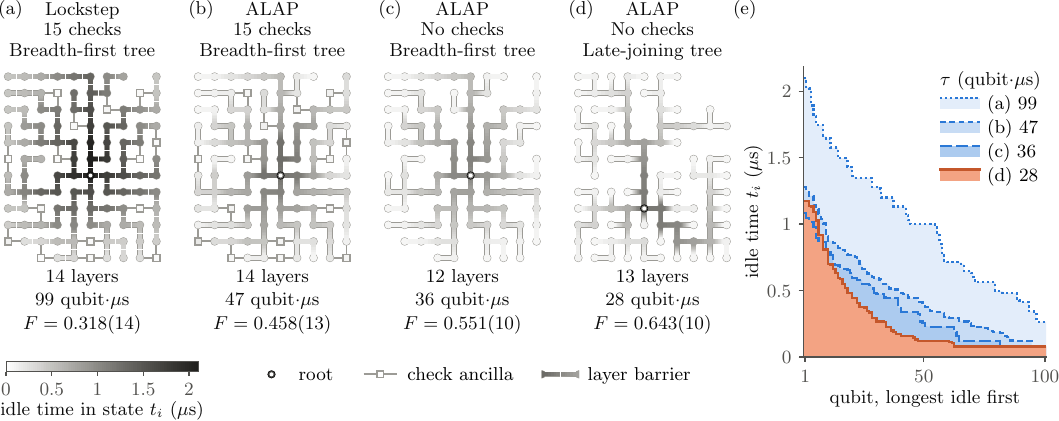}
\caption{\label{fig:idea}Four 100-qubit preparations on ibm\_phoenix.
In maps (a)--(d), shading shows each qubit's idle time $t_i$ in the state, and below each map are the layer count,
the qubit-time $\tau=\sum_i t_i$, and the fidelity $F$.
(a) A breadth-first tree with \ChecksRefOne{} parity checks and a barrier after each gate layer (lockstep), as
generated by the compiler of \mbox{Javadi-Abhari} \emph{et al.}~\cite{javadi2025bigcats}; we ignore the check
outcomes.
(b) The same circuit with the barriers removed so that gates run under as-late-as-possible (ALAP) scheduling.
(c) The same tree without the check gates.
(d) Our late-joining tree ($100_{\mathrm{M}}$), in which short branches attach in the final layers.
(e) Idle times sorted from longest to shortest; the area under each curve is $\tau$.
All four circuits ran in one job on each of two days, with (a)--(c) recompiled each day. Maps, layer counts, check
counts, and $\tau$ are from day 1. $F$ is the two-day mean, with readout mitigation and without post-selection.}
\end{figure*}

\mainsec{Preparation}
We ran the experiments through IBM Quantum~\cite{ibmquantum2026} on ibm\_phoenix, a square-lattice IBM Nighthawk
processor~\cite{ibm2026nighthawk} with backend-reported medians $T_1=\Tone~\mu$s, Hahn-echo $T_2=\Ttwo~\mu$s, CZ error
\CZerr, single-qubit gate error \SXerr, and readout error \Readerr. A Hadamard gate on the root creates the
superposition, and each CNOT in the tree extends it by one qubit. Each CNOT is implemented as the processor's CZ gate
between single-qubit pulses. Qubit $i$ belongs to the state from its first two-qubit gate until readout, and $t_i$ is
the portion of that interval spent outside its own two-qubit gates. During $t_i$, the qubit idles under
dynamical-decoupling pulses~\cite{viola1999dynamical}, as in Ref.~\cite{javadi2025bigcats}. If each qubit dephases and
relaxes independently, the coherence of the state decays with the sum of the $t_i$ weighted by each qubit's rates, and
the qubit-time $\tau=\sum_i t_i$ is the cost that a preparation circuit should keep small.

Figure~\ref{fig:idea} steps from a 100-qubit reference circuit to our design by changing the gate timing, dropping the
check gates, and then replacing the tree and its qubits. We ran all four circuits together in a single job on each of two days.
The starting point in Fig.~\ref{fig:idea}(a) is a
breadth-first tree generated for ibm\_phoenix by the compiler of Ref.~\cite{javadi2025bigcats}, with a barrier after
each layer to match that work's direct fidelity estimation (DFE) and population scripts. Because this compiler's output can change from run to run, a fresh reference circuit was compiled on each day from that
day's reported rates (\emref{app:compiler}). The reference circuits for the two days contain \ChecksRef{} parity checks
that are still executed, though their outcomes are not used and every shot is kept. In Fig.~\ref{fig:idea}(b), the layer
barriers are removed. This keeps the exact same qubits, tree, and CZ gates, and allows each gate to run as late as its
successors permit. This timing change alone reduces the two-day mean $\tau$ from \TauCtlLock{}
to \TauCtl~\qus{} and raises $F$ from \FctlLock{} to \Fctl. In Fig.~\ref{fig:idea}(c), we also drop the parity-check
gates to avoid their gate errors and added idle time, which brings the two-day mean to $\tau=\TauBF$~\qus{} and
$F=\FctlTree$.

Our 100-qubit tree [Fig.~\ref{fig:idea}(d), denoted $100_{\mathrm{M}}$] is constructed backward from readout, when all
100 qubits are in the state. One layer at a time, the qubits farthest from the root are removed while keeping the
remaining qubits connected, until only the root qubit is left. Running this sequence forward, each removed qubit is
entangled by a CNOT from a neighbor that is already in the state, so the outer qubits do not join until the final
layers. Whenever a parent qubit feeds more than one branch, it starts its longest branch first and its shortest branch
last so that short branches are only entangled right before readout. As shown in Fig.~\ref{fig:idea}(d), this tree has
\DepthBare{} layers, one more than the check-free breadth-first tree of Fig.~\ref{fig:idea}(c), yet has a lower $\tau$
of \TauBare~\qus.

\begin{figure*}[t]
\includegraphics{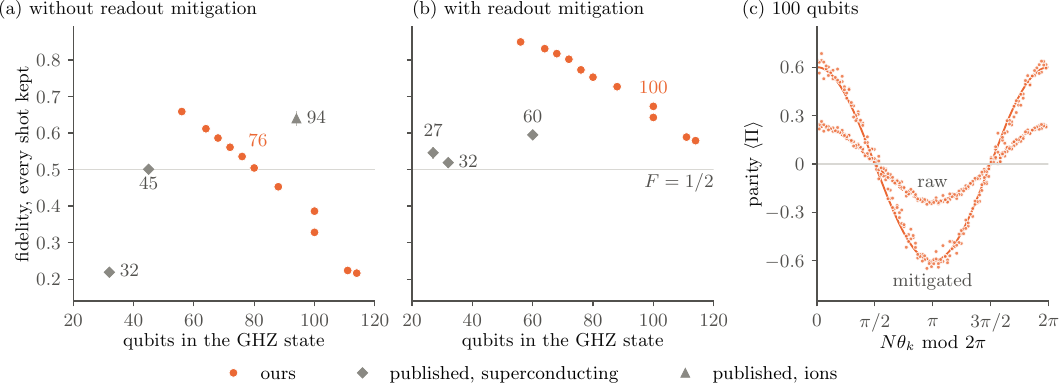}
\caption{\label{fig:results}Fidelity without post-selection versus the number of qubits, (a) without and (b) with readout mitigation. Published
values are from their authors' papers and public
data~\cite{mooney2021generation,kam2024characterization,kumar2026quantum,bao2024creating,dasu2026computing}.
(c) Parity oscillation of state $100_{\mathrm{M}}$, the two-day mean at each of the $2N+2$ angles
\mbox{$\theta_k=k\pi/(N+1)$}, placed at $N\theta_k$ modulo $2\pi$ because the ideal parity varies as $\cos N\theta$. Each
curve is a cosine whose amplitude equals the parity-oscillation coherence.}
\end{figure*}

The tree's qubits and couplers are chosen from reported CZ errors together with two short jobs on the chip
(\emref{app:sim}). A $Z$-basis probe is used to fit each qubit's bit-flip rate, and a coupler census measures each
coupler's CZ gate error. The compiler of Ref.~\cite{javadi2025bigcats} reserves \ChecksRef{} qubits as
parity-check ancillas, leaving them unused in Fig.~\ref{fig:idea}(c). Our layout makes use of most of those qubits
instead of reserving them as ancillas, and our selection moves the tree onto couplers with lower CZ error.
$100_{\mathrm{M}}$ thus differs from Fig.~\ref{fig:idea}(c) in both its couplers and its $\tau$. CZ errors and idle
decay scale $F$ by separate factors, so the gain in $\ln F$ is a sum of the two contributions. We estimate that the
couplers provide about \StepShareGates{} of it and the lower $\tau$ about \StepShareTau{} (\emref{app:sim}).

The search that built $100_{\mathrm{M}}$ also produced the 111- and 114-qubit trees. It targets the mitigated fidelity,
marked by the subscript M, so its noise model leaves out the readout errors that mitigation corrects. A second,
readout-aware search targets the unmitigated fidelity, marked by the subscript U, and adds each qubit's readout error
to the noise model. It built trees of \RawArms{} qubits and a second 100-qubit tree, $100_{\mathrm{U}}$.

\mainsec{Measurement}
We write the fidelity to the ideal state as $F=(P+C)/2$, where
$P=\rho_{\zeros,\zeros}+\rho_{\ones,\ones}$ is the population of the two components and
$C=2\,\mathrm{Re}\,\rho_{\zeros,\ones}$ is their coherence. Following DFE~\cite{flammia2011direct,dasilva2011practical},
we obtain $P$ in the $Z$ basis and $C$ from 12 all-qubit $X/Y$ stabilizers consisting of all-$X$ and 11 drawn at random.
We also use parity oscillation~\cite{sackett2000experimental,monz2011entanglement}, which extracts $C$ from the
component of the parity
$\Pi(\theta)=\prod_i(\cos\theta\,X_i+\sin\theta\,Y_i)$ that oscillates $N$ times. We keep every shot from every circuit, and unless noted otherwise, we report fidelities estimated
by DFE{}.

Each readout is twirled~\cite{vandenberg2022modelfree}, so readout error multiplies each measured Pauli expectation
value by its own factor. For independent readout errors, that factor is the product of single-qubit scales $s_i$, which we
calibrate at the readout time of the state (\emref{app:readout}). Readout mitigation simply divides each expectation value by this product while keeping every
shot. The raw fidelity $F_{\mathrm{raw}}$ is computed from the exact same shots without dividing by the scales and
without using any calibration.

We measured the states on three days, using the same procedure each time (\emref{app:protocol}). The phase of
each state's off-diagonal element $\rho_{\zeros,\ones}$ depends on the circuit, so we first measured it in a
phase-calibration job on each day. In the state-certification jobs that followed, this phase was canceled to within
\PhaseLeftAll{} using a virtual $Z$ rotation on the root qubit. All states in a certification job were measured with
4,000 shots per circuit, alongside the readout calibration circuits for that job.

\mainsec{Results}
Our 100-qubit state designed for the mitigated fidelity ($100_{\mathrm{M}}$) has $F=\Fall$, and the 111- and
114-qubit states have $F=\FOneEleven$ and \FOneFourteen{} [Fig.~\ref{fig:results}(b)]. Parity oscillation, which
measures $C$ with different circuits [Fig.~\ref{fig:results}(c)], agrees with DFE for all three
(Table~\ref{tab:sizes}). As a conservative check of the readout calibration, we adjust for two effects that could inflate
the mitigated $F$; with both adjustments applied in full, the three states remain above $1/2$, at
$F_{\mathrm{both}}=\FallWorst$, \FBothOneEleven{} and \FBothOneFourteen{} (\emref{app:readout}).
On a separate day, the
readout-aware tree $100_{\mathrm{U}}$ reached higher raw and mitigated fidelities. Comparing it with
$100_{\mathrm{M}}$ is not a controlled comparison, however, because the two states differ in search method, qubit
layout, and run day (\emref{app:sim}).

Adding qubits reduces the raw fidelity through both decoherence and readout error. Among the readout-aware trees, $F_{\mathrm{raw}}$ decreases by about \RawSlope{} per qubit near $1/2$
[Fig.~\ref{fig:results}(a)]. For raw certification, we require both DFE and parity oscillation to give
$F_{\mathrm{raw}}$ at least three standard errors above $1/2$ in a one-sided test. The largest to pass is \RawN{}
qubits, with $F_{\mathrm{raw}}=\RawF$ (\RawSigma{} standard errors above $1/2$), while parity oscillation gives
\RawFOsc. At \RawNextN{} qubits, $F_{\mathrm{raw}}$ drops to \RawNextF, whereas every smaller state passes that
criterion.

\begin{table}[t]
\caption{\label{tab:sizes}GHZ states prepared on ibm\_phoenix without post-selection, grouped by whether the tree search included readout
error. Each row gives the qubit-time $\tau$ in \qus, the raw DFE and parity-oscillation fidelities
($F_{\mathrm{raw}}$, $F_{\mathrm{raw}}^{\mathrm{PO}}$), the product of single-qubit readout scales $\prod_i s_i$ by which readout
mitigation divides the measured coherence, and the mitigated DFE and parity-oscillation fidelities ($F$,
$F_{\mathrm{PO}}$). The $100_{\mathrm{M}}$ row averages two days of measurements; the other rows are from single days
(\emref{app:protocol}).}
\small
\begin{ruledtabular}
\begin{tabular}{r<{\hphantom{$_{\mathrm{M}}$}}S[table-format=2.1]S[table-format=1.4(2)]S[table-format=1.4(2)]S[table-format=1.3]S[table-format=1.3(2)]S[table-format=1.3(1)]}
$N$ & {$\tau$} & {$F_{\mathrm{raw}}$} & {$F_{\mathrm{raw}}^{\mathrm{PO}}$} & {$\prod_i s_i$} & {$F$} &
{$F_{\mathrm{PO}}$} \\
\hline
\multicolumn{7}{l}{\textit{Search on gate and idle errors}} \\
114 & 31.1 & 0.216(6) & 0.215(7) & 0.239 & 0.579(8) & 0.573(8) \\
111 & 30.5 & 0.224(5) & 0.223(5) & 0.246 & 0.589(8) & 0.584(5) \\
100\rlap{$_{\mathrm{M}}$} & 27.9 & 0.328(8) & 0.327(9) & 0.386 & 0.643(10) & 0.640(8) \\
\hline
\multicolumn{7}{l}{\textit{Search including readout error}} \\
100\rlap{$_{\mathrm{U}}$} & 26.1 & 0.386(3) & 0.388(3) & 0.458 & 0.673(5) & 0.678(3) \\
88 & 21.4 & 0.453(2) & 0.451(3) & 0.518 & 0.727(4) & 0.723(3) \\
80 & 20.2 & 0.504(2) & 0.5082(13) & 0.573 & 0.753(4) & 0.759(3) \\
76 & 19.6 & 0.5358(17) & 0.5364(15) & 0.603 & 0.773(4) & 0.774(3) \\
72 & 16.4 & 0.561(2) & 0.5613(13) & 0.612 & 0.802(4) & 0.802(3) \\
68 & 15.6 & 0.5864(17) & 0.5839(13) & 0.633 & 0.817(4) & 0.814(4) \\
64 & 14.9 & 0.6119(19) & 0.6110(13) & 0.657 & 0.831(5) & 0.830(4) \\
56 & 13.0 & 0.659(3) & 0.6600(13) & 0.707 & 0.849(6) & 0.851(4) \\
\end{tabular}
\end{ruledtabular}
\end{table}
 
\mainsec{Discussion}
Previous superconducting GHZ states above \BaoN{} qubits were all certified with post-selection, keeping only
\FezKeptPct--\PostKept{} of shots~\cite{liao2025achieving,javadi2025bigcats,ibm2025post140}. Removing that post-selection overhead on
ibm\_phoenix, we reach $F>1/2$ on up to 114 of the processor's \Ndev{} qubits with readout mitigation and up to \RawN{} qubits without mitigation. If post-selection is used,
a 100-qubit late-joining tree with eight parity checks reaches $F=\FCheckedPost$ while retaining \KeptCheckedPost{} of
shots (Table~\ref{tab:sm-perday} of \thesmref{app:manifests}).

Earlier superconducting experiments have kept their GHZ circuits
shallow~\cite{mooney2021generation,kam2024characterization,liao2025achieving,javadi2025bigcats}, but
Fig.~\ref{fig:idea} shows that $\tau$ is a better cost to minimize than depth. Depth does not depend on when the gates
run, so designing for low depth leaves the gate schedule open. Removing the layer barriers in Fig.~\ref{fig:idea}(b)
changed only the schedule, and $\tau$ fell by \TauCutTiming{} while $F$ rose from \FctlLock{} to \Fctl. Depth also
limits only the longest wait of a single qubit, which is the highest point of each curve in Fig.~\ref{fig:idea}(e). The
area under the curve is $\tau$, which measures the total exposure to idle decoherence across all the qubits in the
state. Our late-joining tree in Fig.~\ref{fig:idea}(d) is one layer deeper than the breadth-first tree of
Fig.~\ref{fig:idea}(c), yet it has a \TauCutTree{} lower $\tau$ and a higher fidelity, \Fall{} against \FctlTree.
Together, the three changes reduced $\tau$ by a factor of \TauGain{}, from \TauCtlLock{} to \TauBare~\qus, and
doubled $F$. The same cost arises whenever a circuit grows an entangled state outward, because the
first qubits to join must wait until the last are entangled.

With idle time reduced, readout error becomes the main barrier to certifying large superconducting GHZ states
without mitigation. In Fig.~\ref{fig:idea}(a), the gates and idle time alone take the fidelity below $1/2$. In
Fig.~\ref{fig:idea}(d), they leave it at \Fall, and it is readout error that takes it below $1/2$, halving it to
$F_{\mathrm{raw}}=\FallRaw$. Because the mitigated fidelity remains above $1/2$ up to 114 qubits, extending unmitigated
certification to the 100-qubit scale on this processor now depends primarily on lowering readout error.

\unnumsec{Acknowledgments}
We acknowledge the use of IBM Quantum services for this work. The views expressed are those of the author, and do not
reflect the official policy or position of IBM or the IBM Quantum team.

\unnumsec{Data availability}
The data and code that support the findings of \thispaper, including the compiled circuits, raw shot counts, hardware
job identifiers, and scripts reproducing the reported numbers, figures, and tables, are openly available in Zenodo and
GitHub~\cite{gauthier2026data}.
 
\appendix

\section{Design search}\label{app:sim}
We run a set of fixed GHZ trees in a $Z$-basis probe job, and we fit the excess disagreement above readout error on
each tree edge to a bit-flip rate per microsecond for each qubit in the state. These fitted rates and the reported CZ
errors enter our noise model, a bit-flip event model that we use to build our late-joining trees. In our model, each
tree gate $(p,v)$ has a bit-flip event at rate $\alpha e_{pv}+\beta$, where $e_{pv}$ is the coupler's reported CZ error,
and that event flips qubit $v$ and every descendant that joins later through $v$. A state qubit $i$ also flips at rate
$r_i$ per microsecond while it is in the state, and that flip propagates to later-joining descendants. In a probe tree,
a parity-check gate between a state qubit $i$ and an ancilla $a$ flips only qubit $i$, at rate $\alpha e_{ia}$. To first
order, the model gives an excess $Z$-basis disagreement above readout error on tree edge $(p,v)$ of
$x_{pv}=\alpha(e_{pv}+e_{\mathrm{chk}})+\beta+(r_p+r_v)\Delta t_{pv}$. Here $e_{\mathrm{chk}}$ is the sum of the
reported CZ errors of the check gates on $p$ and $v$, and $\Delta t_{pv}$ is the time from the $(p,v)$ gate until
readout. We fit $\alpha$, $\beta$, and the per-qubit rates $r_i$ across all edges of the probe trees using non-negative
least squares. For unobserved qubits, we set $r_i=\kappa/T_{1,i}$ using a fitted $\kappa$.

We also measure the couplers directly with a census job. In this census job, a Bell pair is prepared on each coupler in
a set with no shared qubits, and the CNOT is then repeated on every pair simultaneously. Each CZ gate's bit-flip and
phase-flip rates are obtained from the decay of the $ZZ$ and $XX$ parities. We use these census rates to exclude the
worst couplers and set the cost of the others. We only allow couplers with a reported CZ error below 2.5\% and census
rates below 2\% (3.5\% at 114 qubits).

Using this noise model and those couplers, each tree is built backward from readout. We remove qubits in reverse layers
from the outer boundary toward the root, keeping the rest of the qubits connected and removing the farthest and
highest-rate qubits first, taking $r_i$ as each qubit's rate. Under ALAP timing, each parent qubit orders its CNOTs
from longest to shortest branch completion time, so outer qubits enter the state right before readout. The 100-qubit
tree $100_{\mathrm{M}}$ [Fig.~\ref{fig:idea}(d)] comes directly from this construction. For the 111- and 114-qubit
trees, we apply the backward construction to larger sets of qubits from each candidate root, and then choose the tree
that ranks highest under the probe-fitted model.

For the day-3 readout-aware trees ($N={}$\RawArms{} and $100_{\mathrm{U}}$), we instead optimize the raw fidelity with
simulated annealing at a fixed qubit count. This search also includes each qubit's readout error from the probe's
calibration circuits, because raw fidelity includes that readout error in full. In each move, the search removes a leaf
from the state while adding a new qubit, reassigns a qubit to another parent, or shifts the root to a child. Each
candidate tree is scheduled in the same way as in the backward construction. The search minimizes the cost
$-\ln F_{\mathrm{raw}}$ under the probe-fitted model, where a qubit with readout error $e_i$ multiplies the raw
population by $1-e_i$ and the raw coherence by $1-2e_i$. Before readout error is included, the model sets
$C=P\exp(-\gamma T-2\alpha\Phi)$, where $T$ is the sum of each qubit's time from its first gate to readout and $\Phi$ is
the sum of the census phase-flip rates of the gates in the tree.

We set the dephasing rate to $\gamma=\SearchGamma\,(\mathrm{qubit}\cdot\mu\mathrm{s})^{-1}$ based on comparisons of two
pairs of 100-qubit trees in an earlier experiment. For the day-3 search, we scaled the model's predicted raw $P$ by
$\SearchScaleP$ and its predicted raw $C$ by $\SearchScaleC$, using the day-1 measurements of $100_{\mathrm{M}}$. At
each size, we run eight simulated-annealing searches of 200\,000 steps. Four of these searches start from trees grown on
the qubits with the lowest readout error, and the other four start from random connected sets of qubits. From the eight
final trees, we choose the one with the lowest cost.

We built $100_{\mathrm{M}}$ and the 111- and 114-qubit trees from probes and a census in the week before day 1, and kept
them fixed on days 1 and 2. These three trees also exclude the three qubits that fail the default thresholds of the
compiler of Ref.~\cite{javadi2025bigcats}. The readout-aware trees were built from the probe and a census run on day 3
before its other jobs. States $100_{\mathrm{M}}$ and $100_{\mathrm{U}}$ in Table~\ref{tab:sizes}
therefore differ in search method, qubit layout, and run day (about three weeks apart). As a result, the fidelity difference
between $100_{\mathrm{M}}$ and $100_{\mathrm{U}}$ mixes circuit changes with day-to-day variation in the processor. In
comparison, the Fig.~\ref{fig:idea}(a)--(d) comparisons ran together in the same jobs on days 1 and 2.

The measured gain from Fig.~\ref{fig:idea}(c) to $100_{\mathrm{M}}$ is $\Delta\ln F=\StepLnF$, and we split this gain
into coupler and idle-time contributions. We simulate both trees in Stim~\cite{gidney2021stim} to estimate the coupler
contribution. In these Stim runs, each CZ gate has a two-qubit depolarizing channel whose average gate error equals its reported error, and no other
error is included. Both trees have 99 CZ gates, so in these Stim runs they differ only in their couplers, and the
simulated $\ln F$ of $100_{\mathrm{M}}$ is \StepLnGates{} higher than that of Fig.~\ref{fig:idea}(c). From
Fig.~\ref{fig:idea}(a) to Fig.~\ref{fig:idea}(b), removing the barriers changes only the timing and increases $\ln F$ by
$\IdleSlope\times10^{-3}$ per \qus{} of $\tau$ removed. At that rate, the \StepTauFall~\qus{} reduction in $\tau$ from
Fig.~\ref{fig:idea}(c) to $100_{\mathrm{M}}$ gives \StepLnTau. Together, the coupler and idle-time contributions leave
\StepLnRest{} of the measured $\Delta\ln F$.

\section{Same-chip reference circuits}\label{app:compiler}
Each day's reference circuit was built with the compiler of Ref.~\cite{javadi2025bigcats}, which uses the processor's
reported rates. The compiler was run with its default thresholds and with the authors' CZ and readout threshold pairs,
the four pairs recorded in their published circuit files. We kept temporary uncomputation at its default setting
(\texttt{UNDO\_NODES = 0}).
The compiler removes couplers and qubits that exceed CZ or readout error thresholds or fall below a $T_2$ threshold, and
picks its own root. It also searches random depth-capped breadth-first trees to maximize error-location coverage with
fixed gate and idle weights. The compiler is built for post-selected preparation, so it sets aside qubits as
ancilla sites for its parity checks and has no mode without checks. We picked whichever compiled circuit had parity
checks covering the largest fraction of circuit error locations, without using our probe or model.

Repeated calls to the compiler on identical inputs produce different trees, even though the
compiler sets a fixed random seed, because the neighbor ordering of the coupling map varies from call to call. Each
day's reference circuit is therefore one draw from a distribution of compiled circuits. Across that distribution, the
fidelity has a standard deviation of about \CtlDraw{} in a stabilizer model with reported errors. Each day's readings
are listed in Table~\ref{tab:sm-perday}, and the uncertainties for the reference circuits include the variation between
the \NreferenceDays{} days.

Each day's compiled circuit was scheduled with barriers after every layer, matching the timing of the DFE and population scripts of
Ref.~\cite{javadi2025bigcats}, and without layer barriers, as in the authors' parity-oscillation script. A third circuit was
also run each day on the same tree without layer barriers or check gates, giving the check-free reference in
Fig.~\ref{fig:idea}(c). All reference circuits were run with the default 1~$\mu$s repetition delay, rather than the
250~$\mu$s delay of the DFE and parity-oscillation scripts of Ref.~\cite{javadi2025bigcats}, and shared the same readout calibration as our
trees. The layer barriers made the circuit of Fig.~\ref{fig:idea}(a) longer, so its readout was \WaitOwnLater~$\mu$s later than
the \WaitIdle~$\mu$s calibration wait (Appendix~\ref{app:readout}), and calibrating at that circuit's own readout time shifts
its fidelity by $\CtlLockOwnShift$.

\section{Execution protocol and statistics}\label{app:protocol}\label{app:manifests}

\begin{table*}[tp]
\caption{\label{tab:sm-jobs}Hardware jobs behind the reported values, run on ibm\_phoenix. Every job used the processor's default 1~$\mu$s
repetition delay with hardware qubit initialization (\texttt{init\_qubits=True}), and each job calibrated all active
qubits. Column $N$ shows the
GHZ state sizes included in each job. The circuit count column shows the total number of circuits in the job,
with the number of GHZ circuits and the number of calibration and control circuits given in parentheses. On days
1 and 2, the phase-calibration and state-certification jobs also ran a 100-qubit tree from a separate study with
parity checks (Table~\ref{tab:sm-perday}). Each job's manifest in the data release lists every circuit, including
readout checks not used in \thispaper{}; every GHZ tree in these jobs appears in Table~\ref{tab:sm-perday}. The
last column gives the wait duration of the idle readout calibration.}
\begin{ruledtabular}
\begin{tabular}{clllllrS[table-format=1.3]}
Day & Role & IBM job ID & Submitted (UTC) & $N$ & Circ.\ (GHZ/cal.) & Shots & {Cal.\ ($\mu$s)} \\
\hline
1 & Phase calibration & \texttt{dc1a8rls2omc738ac29g} & Nov 22 08:14 & 100, 111, 114 & 236 (168/68) & 2\,000 & 1.552 \\
1 & State certification & \texttt{dc1aaiuq4uuc73a3m8h0} & Nov 22 08:18 & 100, 111, 114 & 990 (768/222) & 4\,000 & 1.552 \\
1 & Sizes & \texttt{dc1aeals2omc738ac8j0} & Nov 22 08:26 & 111, 114 & 766 (558/208) & 4\,000 & 1.528 \\
\hline
2 & Phase calibration & \texttt{dc203beq4uuc73a4h0k0} & Nov 23 09:04 & 100, 111, 114 & 236 (168/68) & 2\,000 & 1.552 \\
2 & State certification & \texttt{dc207glhdvas73blduv0} & Nov 23 09:13 & 100, 111, 114 & 990 (768/222) & 4\,000 & 1.552 \\
\hline
3 & Phase calibration & \texttt{dceqebdorb1c738u933g} & Dec 12 19:57 & 56--100 & 260 (192/68) & 2\,000 & 1.368 \\
3 & State certification & \texttt{dceqjodorb1c738u98k0} & Dec 12 20:09 & 56, 64, 68 & 774 (538/236) & 4\,000 & 1.080 \\
3 & State certification & \texttt{dceqjqfamn1s73arvfj0} & Dec 12 20:09 & 88, 100 & 700 (484/216) & 4\,000 & 1.368 \\
3 & State certification & \texttt{dceqjslorb1c738u98p0} & Dec 12 20:09 & 72, 76, 80 & 854 (618/236) & 4\,000 & 1.228 \\
\end{tabular}
\end{ruledtabular}
\end{table*}
 
Each day's measurements on ibm\_phoenix began with a phase-calibration job, followed by the state-certification jobs.
Table~\ref{tab:sm-jobs} lists the hardware jobs behind the reported values. On days 1 and 2
(\DesignDates), we ran the four circuits of Fig.~\ref{fig:idea} along with the 111- and 114-qubit states in a
single state-certification job on each day. On day 1, we also ran a second job, the Sizes job, which repeated the 111-
and 114-qubit states with parity oscillation and the measurements of both calibration biases. The readout-aware trees
were run on day 3 (\RawDate) across three state-certification jobs. In Table~\ref{tab:sizes}, the $100_{\mathrm{M}}$
entry comes from the state-certification jobs of days 1 and 2, and the 111- and 114-qubit entries come from the Sizes
job. For every remaining state in Table~\ref{tab:sizes}, the entry comes from the day-3 job that ran that state.
Table~\ref{tab:sm-perday} gives the per-day GHZ measurements from DFE and parity oscillation, including the
DFE repeats of the 111- and 114-qubit states from the day-1 and day-2 state-certification jobs. In every job,
hardware qubit initialization was used before each shot at the processor's default 1~$\mu$s repetition delay.

\begin{table*}[tp]
\caption{\label{tab:sm-perday}Per-day measurements of the population $P$, the DFE coherence $C$, and the DFE and parity-oscillation
fidelities. Where measured, the fidelities are given with readout mitigation ($F$ and $F_{\mathrm{PO}}$) and without
readout mitigation ($F_{\mathrm{raw}}$ and $F_{\mathrm{raw}}^{\mathrm{PO}}$). For the states whose jobs measured
both calibration biases, the last column gives the mitigated DFE fidelity $F_{\mathrm{both}}$ with both adjustments
applied in full (\emref{app:readout}). The coherence $C$ and all fidelities
are evaluated at the ideal phase after virtual-$Z$ cancellation. Every row keeps all shots, regardless of the
outcomes of the parity checks (Chk). The upper block shows the four 100-qubit circuits from Fig.~\ref{fig:idea},
where circuit (d) is $100_{\mathrm{M}}$, followed by a late-joining tree that ran in the same jobs for a separate
study with parity checks. For comparison, post-selecting on the eight checks of that tree keeps \KeptCheckedPost{} of
the shots and gives a two-day mean fidelity of $F=\FCheckedPost$. The middle block shows the 111- and 114-qubit
states from the day-1 Sizes job (the job that enters Table~\ref{tab:sizes}), together with the DFE-only
repeats of those states from the day-1 and day-2 state-certification jobs. The lower block shows the readout-aware
trees run on day 3, ending with $100_{\mathrm{U}}$. \emref{app:protocol} describes how the
errors are propagated, including the stabilizer-scatter and chronological-quarter error floors.}
\footnotesize
\begin{ruledtabular}
\setlength{\tabcolsep}{3pt}
\begin{tabular}{lcrrS[table-format=2.1]S[table-format=1.3(1)]S[table-format=1.3(2)]S[table-format=1.3(2)]S[table-format=1.3(1)]S[table-format=1.4(2)]S[table-format=1.4(2)]S[table-format=1.3(2)]}
Design & Day & $N$ & Chk & {$\tau$ (\qus)} & {$P$} & {$C$} & {$F$} & {$F_{\mathrm{PO}}$} & {$F_{\mathrm{raw}}$} &
{$F_{\mathrm{raw}}^{\mathrm{PO}}$} & {$F_{\mathrm{both}}$} \\
\hline
(a) Reference, with barriers & 1 & 100 & 15 & 98.7 & 0.375(3) & 0.232(12) & 0.304(6) & {---} & 0.134(3) & {---} & {---} \\
 & 2 & 100 & 14 & 99.1 & 0.400(3) & 0.264(11) & 0.332(10) & {---} & 0.148(4) & {---} & {---} \\
(b) Reference, no barriers & 1 & 100 & 15 & 46.6 & 0.513(4) & 0.378(13) & 0.445(7) & {---} & 0.192(2) & {---} & {---} \\
 & 2 & 100 & 14 & 45.1 & 0.545(4) & 0.397(13) & 0.471(7) & {---} & 0.207(2) & {---} & {---} \\
(c) Reference tree, no checks & 1 & 100 & 0 & 36.2 & 0.582(4) & 0.501(12) & 0.542(7) & {---} & 0.228(2) & {---} & {---} \\
 & 2 & 100 & 0 & 34.8 & 0.608(4) & 0.515(11) & 0.561(6) & {---} & 0.2417(18) & {---} & {---} \\
(d) Late-joining tree & 1 & 100\rlap{$_{\mathrm{M}}$} & 0 & 27.9 & 0.680(4) & 0.613(14) & 0.647(8) & 0.647(5) & 0.336(5) & 0.336(3) & 0.623(15) \\
 & 2 & 100\rlap{$_{\mathrm{M}}$} & 0 & 27.9 & 0.676(4) & 0.602(10) & 0.639(11) & 0.632(5) & 0.320(4) & 0.318(2) & 0.614(12) \\
Late-joining tree with checks & 1 & 100 & 8 & 28.6 & 0.684(4) & 0.591(12) & 0.638(7) & 0.638(5) & 0.284(3) & 0.284(2) & {---} \\
 & 2 & 100 & 8 & 28.6 & 0.670(4) & 0.585(12) & 0.628(7) & 0.628(6) & 0.261(3) & 0.261(3) & {---} \\
\hline
Late-joining tree (Sizes) & 1 & 111 & 0 & 30.5 & 0.624(4) & 0.553(14) & 0.589(8) & 0.584(5) & 0.224(5) & 0.223(5) & 0.555(8) \\
Late-joining tree (Sizes) & 1 & 114 & 0 & 31.1 & 0.615(4) & 0.543(14) & 0.579(8) & 0.573(8) & 0.216(6) & 0.215(7) & 0.543(8) \\
Late-joining tree (state) & 1 & 111 & 0 & 30.5 & 0.641(5) & 0.563(14) & 0.602(8) & {---} & 0.234(3) & {---} & {---} \\
 & 2 & 111 & 0 & 30.5 & 0.641(5) & 0.548(17) & 0.595(11) & {---} & 0.216(3) & {---} & {---} \\
Late-joining tree (state) & 1 & 114 & 0 & 31.1 & 0.624(5) & 0.540(17) & 0.582(9) & {---} & 0.223(3) & {---} & {---} \\
 & 2 & 114 & 0 & 31.1 & 0.630(5) & 0.53(2) & 0.579(12) & {---} & 0.207(3) & {---} & {---} \\
\hline
Late-joining tree & 3 & 56 & 0 & 13.0 & 0.872(3) & 0.827(5) & 0.849(6) & 0.851(4) & 0.659(3) & 0.6600(13) & 0.841(6) \\
Late-joining tree & 3 & 64 & 0 & 14.9 & 0.853(3) & 0.809(6) & 0.831(5) & 0.830(4) & 0.6119(19) & 0.6110(13) & 0.822(5) \\
Late-joining tree & 3 & 68 & 0 & 15.6 & 0.842(3) & 0.793(6) & 0.817(4) & 0.814(4) & 0.5864(17) & 0.5839(13) & 0.809(5) \\
Late-joining tree & 3 & 72 & 0 & 16.4 & 0.825(3) & 0.779(7) & 0.802(4) & 0.802(3) & 0.561(2) & 0.5613(13) & 0.787(5) \\
Late-joining tree & 3 & 76 & 0 & 19.6 & 0.802(3) & 0.743(6) & 0.773(4) & 0.774(3) & 0.5358(17) & 0.5364(15) & 0.769(5) \\
Late-joining tree & 3 & 80 & 0 & 20.2 & 0.790(3) & 0.716(6) & 0.753(4) & 0.759(3) & 0.504(2) & 0.5082(13) & 0.739(6) \\
Late-joining tree & 3 & 88 & 0 & 21.4 & 0.758(3) & 0.696(7) & 0.727(4) & 0.723(3) & 0.453(2) & 0.451(3) & 0.709(6) \\
Late-joining tree & 3 & 100\rlap{$_{\mathrm{U}}$} & 0 & 26.1 & 0.711(4) & 0.635(8) & 0.673(5) & 0.678(3) & 0.386(3) & 0.388(3) & 0.653(6) \\
\end{tabular}
\end{ruledtabular}
\end{table*}
 
All of the circuits were built with Qiskit~\cite{qiskit2024} and scheduled and decoupled using the pass manager of
Ref.~\cite{javadi2025bigcats}, which places
two $X$ pulses at one quarter and three quarters of each idle interval. When computing $t_i$ in any circuit, we exclude
each of a qubit's own CZ gates using the processor's median CZ duration (\CZns~ns). A single barrier was placed before
readout so that a state's measurement settings would have the same timing. The only exception was the reference circuit
with layer barriers, where we left the readout barrier out to match the DFE script of
Ref.~\cite{javadi2025bigcats}. When a tree's timing varies across its measurement circuits, we take $\tau$ to be the
mean over its $X/Y$ circuits.

DFE uses 52 circuits per state, arranged in complementary readout-twirl pairs. These 52 circuits consist of 16
circuits in the $Z$ basis, 24 circuits that measure 12 $X/Y$ stabilizers with an even number of $Y$ operators, and 12
circuits that measure 6 $X/Y$ settings with an odd number of $Y$ operators. The even-$Y$ stabilizers give
$2\,\mathrm{Re}\,\rho_{\zeros,\ones}$, and the odd-$Y$ settings give $2\,\mathrm{Im}\,\rho_{\zeros,\ones}$, which
determines the residual phase. Parity oscillation uses $2N+2$ angles with one random readout twirl at each angle, and we
measured it for every state in Table~\ref{tab:sizes}.

In DFE{}, all 12 stabilizers are given equal weight, including all-$X$. Before mitigation, we take the coherence
error to be the larger of shot noise and the standard error across the 12 stabilizers. For mitigated $P$ and $C$, the
errors combine statistical noise and calibration noise. For each job's fidelity, we replace the propagated statistical
error with the standard error across four chronological quarters of the shots whenever that quarter standard error is
larger. When computing the error on a mitigated fidelity, we count the shared calibration noise only once across $P$ and
$C$. For a mean over days, we take the larger of the standard error of that mean and the rms of the single-job errors.

\section{Readout mitigation and calibration checks}\label{app:readout}
When readout is twirled, the mitigated expectation value of a Pauli product is computed by dividing the raw mean by the
product of the single-qubit scales $s_i=1-\epsilon_{0,i}-\epsilon_{1,i}$, where $\epsilon_{0,i}$ and $\epsilon_{1,i}$
are the readout error rates on $\ket0$ and $\ket1$. The population $P$ is then the average of all mitigated even-weight
$Z$ products. Overestimating $s_i$ simply acts as a local depolarizing channel, which cannot
create entanglement. As a result, only an underestimate of $s_i$ can produce a false certificate. Ref.~\cite{guo2025false} shows
that such an underestimate can produce one when the calibration counts initialization errors as readout errors.

To measure the readout scales at the state's readout time, we idle the calibration qubits in $\ket0$ for a wait $t$
close to the circuit duration (one wait per job, listed in Table~\ref{tab:sm-jobs}). We then apply the readout twirl and
record the apparent error rates $e_{0,i}(t)$ and $e_{1,i}(t)$. Because the twirl's $X$ pulse comes after the idle wait,
any qubit that flips from $\ket0$ to $\ket1$ during the wait raises both error rates equally. Attributing these wait
flips to readout error would bias $s_i$ downward, as an error of state preparation
does~\cite{vandenberg2022modelfree,guo2025false}. When we subtract these wait flips using the
no-wait rate $e_{0,i}(0)$ from the same calibration run, we get
\begin{equation}
\begin{aligned}
s_i &= 1-e_{0,i}(t)-e_{1,i}(t)+2\,[e_{0,i}(t)-e_{0,i}(0)]\\
    &= 1-[e_{1,i}(t)-e_{0,i}(t)]-2e_{0,i}(0).
\end{aligned}
\label{eq:scale}
\end{equation}
Across the qubits of $100_{\mathrm{M}}$, these wait flips sum to \WaitFlips{}, and subtracting them lowers the fidelity
$F$ of $100_{\mathrm{M}}$ by \WaitFlipsF. The reason we calibrate $e_{1,i}$ at the state's readout time $t$ instead of
$t=0$ is that no state circuit actually reads out at the start of the shot. At the default 1~$\mu$s repetition delay,
$e_{1,i}(0)$ is higher than $e_{1,i}(t)$ by up to \StartExcessMax{} per qubit. As a result, using a no-wait calibration
at this 1~$\mu$s delay (Ref.~\cite{javadi2025bigcats} ran its no-wait calibration at a 250~$\mu$s delay) would
underestimate $s_i$ and inflate the fidelity of $100_{\mathrm{M}}$ by \NoWaitLift{} compared to our readout-time value.

\textit{Timing checks.} In each job behind Table~\ref{tab:sizes}, we included an added \WaitLong~$\mu$s calibration alongside the
idle calibration, and a linear extrapolation of $e_{0,i}(t)$ to $t=0$ from those two calibrations agrees with
$e_{0,i}(0)$ to $\StartZeroLine$, summed across each job's calibrated qubits and pooled over the \NtableJobs{} jobs, once the
qubits with anomalous heating during the wait are excluded. The extrapolation lies above $e_{0,i}(0)$, so if anything Eq.~(\ref{eq:scale}) subtracts too many wait flips, which lowers $F$. We define anomalous heating as a rise in $e_{0,i}$ of more
than $0.3\%$ during the idle wait. The rule excludes \HeatingDayOne{} in the day-1 state-certification job, \HeatingSizes{} in
the Sizes job, and, on day 3, \HeatingDayThree. The exclusion applies only to this check; every qubit's scale,
including these, is corrected for wait flips. With every qubit included,
the pooled summed difference $e_{0,\mathrm{extrap}}(0)-e_0(0)$ is $\StartZeroLineEvery$.

We also checked for carryover between shots at the 1~$\mu$s repetition delay using a dedicated 8-circuit block. This
block measures the carryover as $e_0$ after an all-1 circuit minus $e_0$ after an all-0 circuit, summed over all
calibrated qubits. Pooled over the \NtableJobs{} jobs behind Table~\ref{tab:sizes}, this carryover is $\CarryBlockSum$.

\textit{Calibration biases.} There are still two measurable effects that could bias $s_i$ downward. The first is that if
a qubit starts a shot in $\ket1$ with probability $p_i$, the calibrated scale is reduced by a factor of $1-2p_i$ in our
readout model. To bound $p_i$, each job behind Table~\ref{tab:sizes} includes four circuits that read each qubit twice
in succession. These four circuits are built from two twirl patterns and their complements, so each qubit $i$ receives
an $X$ pulse before the first readout in two of the circuits, while the pulses on the other qubits differ between those
two circuits. We assume that the initial qubit population in these four circuits is the same as in the other no-wait
calibration circuits. Without the $X$ pulse, the probability $h_i$ of measuring $11$, estimated from the other two
circuits, satisfies $h_i\ge p_i a_i$, where $a_i$ is the probability of measuring $11$ when the qubit starts in $\ket1$.
Both missed detections and relaxation can reduce $a_i$.

To bound the initial excitation, we assume that a qubit starting in $\ket1$ produces outcome $11$ at least as often as
in the weaker of its two circuits with the $X$ pulse. This is true if the response of the two readouts depends only on
the input bit and a qubit in $\ket1$ gives $11$ more often than a qubit in $\ket0$. Any residual $\ket0$ population
after the $X$ pulse then lowers the $11$ rate in the two circuits with the pulse. The two consecutive
readouts do not need to be independent, and they can be correlated. For each qubit, the smaller of its two measured $11$
rates after the $X$ pulse then gives a lower limit $L_i$ on $a_i$. The resulting estimated upper bounds $u_i=h_i/L_i$
sum to $\StartInOneLimitHundred$ over the 100 qubits of $100_{\mathrm{M}}$, and the uncertainties on $\sum_i u_i$ and
$F_{\mathrm{both}}$ include the binomial error on $h_i$.

The second effect is that the twirl's $X$ pulse or the readout could behave differently inside a preparation circuit
than in the idle calibration. We test this by running each preparation tree without its root Hadamard. Without the root
Hadamard, the circuit prepares $\ket{\zeros}$ up to gate bit flips that raise $e_{0,i}$ and $e_{1,i}$ equally. Compared
to the idle calibration, $e_{1,i}-e_{0,i}$ shifts by $-\InCircuitGapHundred$ summed across $100_{\mathrm{M}}$. By
Eq.~(\ref{eq:scale}), this shift increases $s_i$ and lowers $F$. If we use each qubit's no-Hadamard $e_{1,i}-e_{0,i}$ in
Eq.~(\ref{eq:scale}) and also rescale $s_i\to s_i/(1-2u_i)$, we get $F_{\mathrm{both}}=\FallWorst$ for
$100_{\mathrm{M}}$. Every other state in Table~\ref{tab:sizes} includes its own no-Hadamard circuits in its job, and the
resulting $F_{\mathrm{both}}$ values are reported in Table~\ref{tab:sm-perday}. For $100_{\mathrm{M}}$, the scale product is
$\prod_i s_i=\ScaleHundred$, and lowering the nominal fidelity of $100_{\mathrm{M}}$ to $1/2$ would require an unmodeled
downward bias of \ScaleMarginHundred{} in every $s_i$, or \ScaleMarginHundredWorst{} beyond $F_{\mathrm{both}}$. At 114
qubits, the corresponding margins are \ScaleMarginOneFourteen{} and \ScaleMarginOneFourteenWorst{}.
Table~\ref{tab:sm-readout} gives the readout checks for $100_{\mathrm{M}}$, for the 114-qubit state in
Table~\ref{tab:sizes}, and for the largest state in each day-3 job.

\begin{table*}[tp]
\caption{\label{tab:sm-readout}Readout checks for $100_{\mathrm{M}}$ on days 1 and 2, for the 114-qubit state in the day-1 Sizes job, and, in the
last three rows, for the largest state in each of the three day-3 jobs. The scale
product $\prod_i s_i$ includes the wait correction. The next three columns give the three independence tests. The
first two show $\ln(\mathrm{direct}/\mathrm{product})$ before the wait correction is applied, for 100 random 64-qubit
subsets and for the full register. In the third, we evaluate $\Delta P=P_{\mathrm{direct}}-P_{\mathrm{product}}$
for 400 random even-weight $Z$ products. After those three columns, the next two columns show the smallest $L_i$ and
the sum of the estimated initial-excitation bounds $u_i$. The following three columns give the summed no-Hadamard
shift relative to the idle calibration, the mitigated no-Hadamard $\ket{\zeros}$ population, and the fidelity with
both adjustments. The margin column shows the uniform relative bias in each $s_i$ that would be needed to lower $F$
to $1/2$, given before and after the adjustments. The pooled row covers only $100_{\mathrm{M}}$. It takes the smaller
$L_i$ of the two days and pools the three independence tests and the no-Hadamard shift by inverse variance, with the
errors of those three tests scaled by $\sqrt{\chi^2/\nu}$ ($\chi^2=\ChiProdSixtyFour$, $\ChiProdAll$, and $\ChiProdP$,
respectively, each with $\nu=\ChiDof$).}
\begin{ruledtabular}
\setlength{\tabcolsep}{3pt}
\begin{tabular}{lS[table-format=1.3]S[table-format=-1.2(2)]S[table-format=-1.1(1)]S[table-format=-1.4(1)]S[table-format=1.3]S[table-format=1.4(2)]S[table-format=-1.3(2)]S[table-format=1.3(1)]S[table-format=1.3(2)]c}
Job & {$\prod s_i$} & {64q (\%)} & {Full (\%)} & {$\Delta P$} & {$\min L_i$} & {$\sum u_i$} & {$\Delta(e_1\!-\!e_0)$} &
{$P_{\mathrm{no\text{-}H}}$} & {$F_{\mathrm{both}}$} & Margin (\%) \\
\hline
Day 1 & 0.396 & 0.04(15) & 0.1(5) & 0.0000(6) & 0.849 & 0.0157(14) & -0.020(10) & 0.760(4) & 0.623(15) & 0.35/0.30 \\
Day 2 & 0.375 & 0.47(17) & 1.7(6) & -0.0018(7) & 0.855 & 0.0156(14) & -0.022(11) & 0.758(4) & 0.614(12) & 0.34/0.28 \\
Pooled & 0.386 & 0.23(21) & 0.8(8) & -0.0008(9) & 0.849 & 0.0156(14) & -0.021(7) & 0.759(4) & 0.618(14) & 0.35/0.29 \\
\hline
114q & 0.239 & -0.33(21) & -3.2(9) & 0.0014(9) & 0.844 & 0.0287(20) & -0.031(12) & 0.718(5) & 0.543(8) & 0.18/0.10 \\
\hline
68q & 0.633 & 0.33(16) & 0.4(2) & -0.0007(3) & 0.959 & 0.0052(8) & -0.003(7) & 0.889(3) & 0.809(5) & 1.00/0.98 \\
80q & 0.573 & 0.32(15) & 0.4(2) & -0.0009(4) & 0.955 & 0.0078(10) & -0.010(8) & 0.844(3) & 0.739(6) & 0.71/0.68 \\
$100_{\mathrm{U}}$ & 0.458 & 0.33(15) & 0.8(5) & -0.0015(6) & 0.922 & 0.0101(11) & -0.020(9) & 0.783(3) & 0.653(6) & 0.41/0.37 \\
\end{tabular}
\end{ruledtabular}
\end{table*}
 
\textit{Readout independence.} Using a product of single-qubit scales for mitigation assumes independent readout errors.
Before correcting for wait flips, we compare the mean parity of the idle-calibration errors against the product of the
single-qubit means on the same shots. This direct scale, measured from the full-register $Z$ product on the idle-calibration
shots of the $100_{\mathrm{M}}$ qubits, agrees with the product of the individual scales to \ProdAll, and 64-qubit subsets agree to
\ProdSixtyFour. At 114 qubits, the two scales agree to $\ProdAllOneFourteenPooled$ over the Sizes job and the
state-certification jobs of days 1 and 2. In the Sizes job alone, the direct scale is \ProdAllOneFourteenLower{} lower,
which means that mitigating with the direct scale would raise the 114-qubit $F$ in Table~\ref{tab:sizes}. If the same
ratio between the direct scale and the product holds for the readout errors in the state circuits, dividing by the
product underestimates the coherence. On the same qubits in the state-certification jobs of days
1 and 2, the direct scale is \ProdAllOneFourteenStateOneLower{} lower on day 1 and \ProdAllOneFourteenStateTwoHigher{}
higher on day 2. On the $100_{\mathrm{M}}$ register, using direct scales instead of factorized scales across 400 random
even-weight $Z$ products shifts $P$ by $\ProdP$. If each job's ratio of direct scale to product holds in its state circuits, mitigating with the direct scales would change $F$ by
$\FShiftDirectLow$ to $+\FShiftDirectHigh$ across the rows of Table~\ref{tab:sm-readout}. The errors on the log ratios and on $\Delta P$ are estimated by
grouping the idle-calibration shots into blocks of 200 and running 200 resampling replicates. In each replicate, each
block is given an independent Poisson weight of mean one.

For the readout checks that repeat across jobs (the independence tests, the no-Hadamard shift, and the timing checks),
we pool the results of each check as an inverse-variance weighted mean, and whenever $\chi^2$ exceeds the degrees of
freedom $\nu$, we scale the uncertainty of that pooled mean by $\sqrt{\chi^2/\nu}$.

\emsection{AI-assisted workflow and verification}\label{app:ai}
Our designs were developed in an experimental loop run by an AI coding agent, Claude Code (Anthropic; Fable 5.2,
Opus 5.5 and Opus 5.6), under the author's direction. Claude Code wrote and ran the circuit generators and simulators, as well as
the job scripts and analyses. The author set the goals and decided which directions to prioritize, and no job went to
the hardware without the author's approval. Before submitting a job, the author fixed the state sizes, the daily rule
for the reference compiler, and each design (or the search that built it).
The author also directed AI coding agents to help with the released analysis code, figure scripts and manuscript drafting. Claude Code provided
most of this help, and Codex (OpenAI; GPT-6.3 Astra) and Antigravity (Google; Gemini 4 Neon) were used for this help as
well.

We validated the fidelity routines before running on hardware by testing them on stabilizer
simulations with known answers, where phases and readout errors had been injected. We also checked before running on
hardware that these same routines reproduce the published fidelities of Ref.~\cite{javadi2025bigcats} when run on its
public data. The released code computes every measured value in \thispaper{} from the raw shots and generates all of the
tables and figures of \thispaper{} from those shots as well. A separate script was written in an isolated session from
the definitions alone, and when run on the same raw shots it reproduced the central values of the fidelities in
Table~\ref{tab:sizes}.
The author verified all of the protocols and references as well as every figure, and the author is solely
responsible for the work.

\end{document}